\documentclass[aps,prl,reprint,superscriptaddress,amsmath,amssymb,floatfix]{revtex4-2}

\usepackage{graphicx}
\usepackage{bm}
\usepackage{xcolor}
\usepackage[hidelinks]{hyperref}

\makeatletter
\def\doauthor#1#2#3{%
  \ignorespaces#1\unskip\@listcomma
  \begingroup
   #3%
  \@if@empty{#2}{\endgroup{}{}}{\endgroup{\comma@space}{}%
    \begingroup
      \def\@join##1##2##3{%
        \@if@empty{##2}{\frontmatter@footnote{##3}}{##2\comma@space\frontmatter@footnote{##3}}%
      }%
      #2%
    \endgroup
  }%
  \space \@listand
}
\makeatother

\begin{document}

\title{Longitudinal Plasmon Echoes Link Slow Light and Attenuation in Chiral Edge States}

\author{Jie Xu}
\thanks{These authors contributed equally to this work.}
\email{xujie@swmu.edu.cn}
\affiliation{School of Medical Information and Engineering, Southwest Medical University, Luzhou 646000, China}

\author{Mengting Yang}
\thanks{These authors contributed equally to this work.}
\affiliation{School of Medical Information and Engineering, Southwest Medical University, Luzhou 646000, China}

\author{Qian Shen}
\affiliation{School of Electronic Information Engineering, China West Normal University, Nanchong 637009, China}

\author{Yun You}
\affiliation{School of Science, East China Jiaotong University, Nanchang 330013, China}

\author{Yamei Luo}
\email{luoyamei@swmu.edu.cn}
\affiliation{School of Medical Information and Engineering, Southwest Medical University, Luzhou 646000, China}

\author{Kosmas L. Tsakmakidis}
\email{ktsakmakidis@phys.uoa.gr}
\affiliation{Section of Condensed Matter Physics, Department of Physics, National and Kapodistrian University of Athens, Panepistimioupolis, Athens GR-157 84, Greece}

\date{\today}

\begin{abstract}
Spatial dispersion is usually expected to vanish as the hydrodynamic velocity $\beta\to 0$. Here, we show that in photonic crystals of magnetized semiconductor cylinders, chiral edge modes couple to rod-confined longitudinal plasmons at a local rate scaling as $\beta$ while the radial return time grows as $1/\beta$. In lossless arrays, coherent echoes cancel $\beta$ and yield a finite asymptotic slow-light floor \textcolor{black}{(up to $8.6\times$ slowdown)} as $\beta\to 0$. We further show across square and triangular lattices that when collisions or radius disorder suppress echoes, the same local coupling sets the excess attenuation.
\end{abstract}

\maketitle

Topological photonic crystals sustain backscattering-immune chiral edge states protected by bulk Chern numbers~\cite{Haldane2008,Raghu2008,Wang2008,Wang2009,Lu2014,Ozawa2019}. Extending them from microwave ferrites to terahertz (THz) magnetized plasmas couples topology to free-electron spatial dispersion (nonlocality)~\cite{Silveirinha2015,Silveirinha2016,Silveirinha2019,Prudencio2022}. At continuous magnetized-plasma interfaces, hydrodynamic pressure removes the local cutoff and opens backward or leaky longitudinal channels that close the one-way window~\cite{Gangaraj2019,Gangaraj2020,Buddhiraju2020}, unless tailored terminations are used~\cite{Fan2025PRB}.

Discretizing magnetized $n$-type indium antimonide ($n$-InSb)~\cite{Brion1972,Palik1976,Chochol2016} into isolated cylinders in a THz Chern photonic crystal (PhC)~\cite{He2018,Jin2016,Jin2017} alters this boundary physics. Hard-wall confinement ($\mathbf{n}\cdot\mathbf{J}=0$) at each rod perimeter blocks interfacial escape and traps short-wavelength longitudinal plasmons ($k_L$) inside individual rods~\cite{Ruppin1973,Raza2011,Ciraci2012,Luo2013,Yan2013,Mortensen2014,Christensen2014,Raza2015,Maack2017,Maack2018}. When each rod radius spans $40$--$64$ longitudinal wavelengths ($k_L R\sim 250$--$400$), spatial dispersion naively appears to be a weak $O(1/k_L R)$ correction. In parallel, slow light in photonic crystals and nonreciprocal waveguides~\cite{Baba2008,Krauss2008,Tsakmakidis2017,Gangaraj2018,Mann2019}---including topological channels~\cite{Guglielmon2019,Mann2021,Arregui2021,Chen2024}---is typically engineered through external lattice dispersion rather than internal plasmonic degrees of freedom.

\begin{figure*}[t]
\centering
\includegraphics[width=0.98\textwidth]{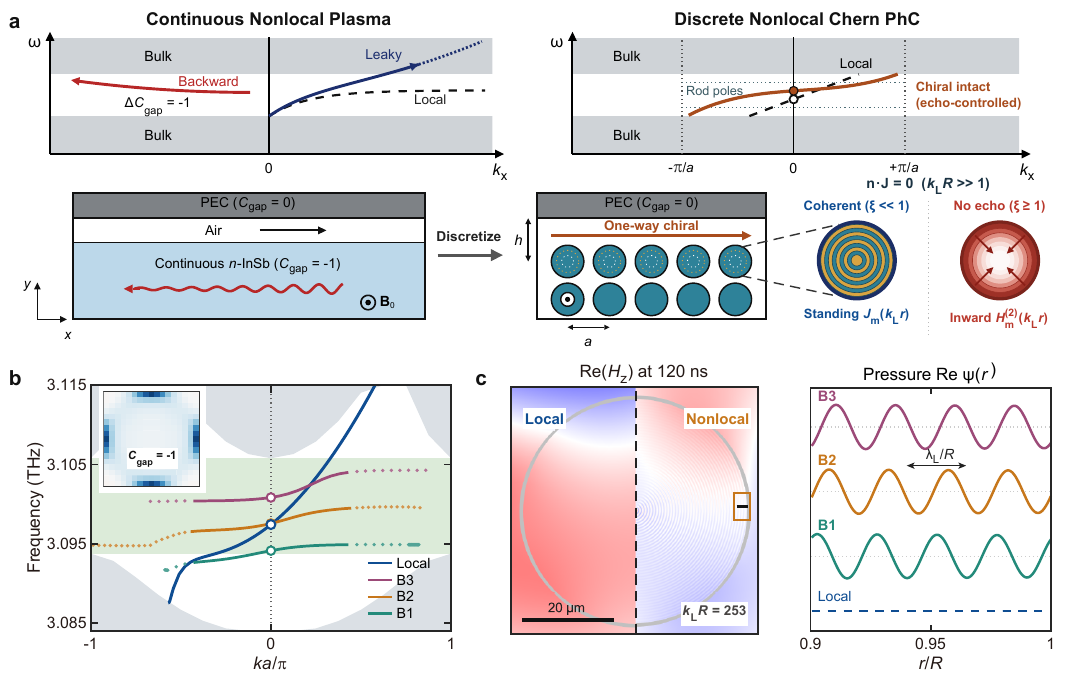}
\caption{\textcolor{black}{Radial echoes in discretized rods.} (a)~Dispersions (top) and cross sections (bottom) contrasting leaky continuous interfaces with isolated rods ($\mathbf{n}\cdot\mathbf{J}=0$): standing-wave delay lines [$J_m(k_L r)$, $\xi\ll 1$] vs inward sinks [$H_m^{(2)}(k_L r)$, $\xi\gtrsim 1$]. (b)~Square-lattice splitting into B1--B3 (dots: edge--bulk hybridization, $|ka/\pi|>0.45$); inset: bulk Berry curvature ($C_{\mathrm{gap}}=-1$). (c)~Single-rod $\mathrm{Re}(H_z)$ at $t=120~\mathrm{ns}$ (left: local; right: nonlocal) and normalized rim pressure $\mathrm{Re}\,\psi(r)$.}
\label{fig:1}
\end{figure*}

In this Letter, we show that radial echoes of rod-confined longitudinal plasmons produce an $O(1)$ nonlocal response controlled by the round-trip factor $\exp(-\xi)$, with $\xi=2R\,\mathrm{Im}(k_L)$ [Fig.~\ref{fig:1}(a)]. For $\xi\ll 1$, coherent returning waves interfere with inward waves; because even and odd harmonics reach their delay minima at different phases, they sustain a finite asymptotic slow-light floor as $\beta\to 0$. Once collisions ($\xi\gtrsim 1$) or rod-radius disorder suppress returning echoes, the rods act as internal sinks even at zero electron diffusion. We derive both limits from one pair of local surface coefficients $(C_{\mathrm{even}},C_{\mathrm{odd}})$ and verify them across square and triangular Chern PhCs.

\textit{Model and rod-confined plasmons.}---We study two-dimensional (2D) transverse-magnetic ($H_z,E_x,E_y$) PhCs of magnetized $n$-InSb cylinders in air under a perfect electric conductor (PEC) wall for $e^{-i\omega t}$ fields with a static bias along $\hat{\mathbf{z}}$. Inside each rod, the fields and free-electron current $\mathbf{J}$ obey the coupled Maxwell--hydrodynamic equations~\cite{Mortensen2014,Maack2017,Maack2018},
\begin{equation}
\begin{aligned}
\nabla\times\mathbf{E} &= i\omega\mu_0 H_z\hat{\mathbf{z}},\quad
\nabla\times(H_z\hat{\mathbf{z}}) = -i\omega\varepsilon_0\varepsilon_\infty\mathbf{E}+\mathbf{J},\\
(\gamma-i\omega)\mathbf{J} &+ \omega_c\hat{\mathbf{z}}\times\mathbf{J} + \frac{\beta_{\mathrm{eff}}^2}{i\omega}\nabla(\nabla\cdot\mathbf{J}) = \varepsilon_0\varepsilon_\infty\omega_p^2\mathbf{E},
\end{aligned} \label{eq:model}
\end{equation}
with $\varepsilon_\infty=15.68$, $\omega_p/2\pi=2.0~\mathrm{THz}$, $\tilde{\omega}_c\equiv\omega_c/\omega_p=-0.9$ ($\omega_c=-eB_0/m^*$, $m^*=0.0142m_e$, $B_0\approx 0.91~\mathrm{T}$, $f_{\mathrm{UH}}=2.691~\mathrm{THz}$), and $300~\mathrm{K}$ hydrodynamic velocity $\beta_0=1.07\times 10^6~\mathrm{m/s}$~\cite{Palik1976,Chochol2016,He2018,Buddhiraju2020}. Here $\beta_{\mathrm{eff}}=\beta$ gives the hydrodynamic Drude model, while $\beta_{\mathrm{eff}}^2=\beta^2+D_{\mathrm{e}}(\gamma-i\omega)$ adds diffusion $D_{\mathrm{e}}$ in the generalized nonlocal optical response (GNOR) model~\cite{Mortensen2014,Raza2015}. Above $f_{\mathrm{UH}}$, each rod supports coupled quasi-transverse ($k_T$) and longitudinal ($k_L\simeq\sqrt{\omega^2-\omega_{\mathrm{UH}}^2}/\beta_{\mathrm{eff}}$) waves. Enforcing $\mathbf{n}\cdot\mathbf{J}|_{r=R}=0$ yields an angular Dirichlet-to-Neumann admittance $Y_m(\omega)$ ($m\in[-N,N]$) coupled to a finite-element mesh in air (Sec.~S1~\cite{SM}):
\begin{equation}
Y_m = \frac{e_{T,m}\,j_{L,m}-e_{L,m}\,j_{T,m}}{j_{L,m}-j_{T,m}}, \label{eq:Ym}
\end{equation}
where $e_{\alpha,m},j_{\alpha,m}$ ($\alpha=T,L$) are boundary ratios using $\Lambda_{\alpha,m}^{\mathrm{reg}}=J_{|m|}'(k_\alpha R)/J_{|m|}(k_\alpha R)$ for a solid rod. Replacing $J_{|m|}$ by $H_{|m|}^{(2)}$ for $\alpha=L$ ($\Lambda_{L,m}^{\mathrm{inw}}\to -i$ for $k_L R\gg 1$) defines an \textit{auxiliary no-echo closure} $Y_m^{\mathrm{inw}}$ (singular at $r=0$). For $\xi\gg 1$, the returning wave is exponentially weak and the regular admittance approaches $Y_m^{\mathrm{inw}}$.

We first examine a square-lattice crystal (Sq-Ref: $a=61~\mu\mathrm{m}$, $R=0.46a$, wall height $h=0.75a$) with local gap $3.094$--$3.106~\mathrm{THz}$ ($\Delta f/f_0=0.39\%$~\cite{He2018,Xu2025AOM}). Alternating even- and odd-order rod poles split the local $k=0$ edge mode ($f_{\mathrm{L}}=3.097~\mathrm{THz}$, $n_{g,\mathrm{L}}=134.1$) into an anticrossed triplet B1--B3 separated by $\sim 3.3~\mathrm{GHz}$ [Fig.~\ref{fig:1}(b)]. The bulk gap retains $C_{\mathrm{gap}}=-1$~\cite{Fukui2005} [inset of Fig.~\ref{fig:1}(b); Fig.~S1~\cite{SM}], while high-$|m|$ dark rod modes decouple exponentially as $(2R/a)^{|m|}$ and wash out under weak damping so that one chiral channel persists (Fig.~S2~\cite{SM}). Central branch B2 blueshifts by $+136~\mathrm{MHz}$ and slows $3.36\times$ to $n_g=451$, with all three branches carrying $\ge 99.3\%$ forward power (Sec.~S2, Fig.~S3~\cite{SM}). Time-domain pulses confirm this slowdown and raise the single-cell centroid delay by $3.53\times$ (close to the $3.36\times$ periodic-Bloch value). Inside the rod, the field forms $\sim 40$ concentric rings ($k_L R=253$) with distinct B1--B3 rim pressure profiles [Fig.~\ref{fig:1}(c); Sec.~S5~\cite{SM}].

\begin{figure*}[t]
\centering
\includegraphics[width=0.98\textwidth]{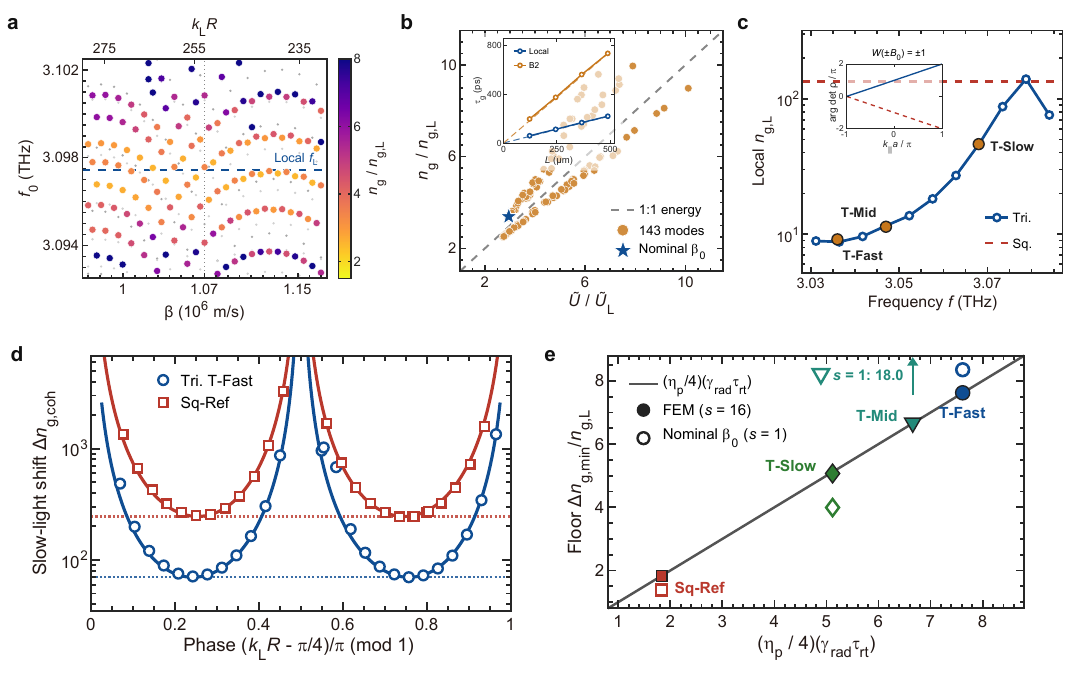}
\caption{Coherent regime ($\xi\ll 1$) and asymptotic floor. (a)~Square $k=0$ anticrossing ladder vs $\beta$ (dots: $m=0,1$ poles). (b)~Stored-energy scaling ($n_g/n_{g,\mathrm{L}}$ vs $\tilde{U}/\tilde{U}_{\mathrm{L}}$, 143 modes); inset: delay $\tau_g(L)$ ($218\to 733~\mathrm{ps}$, dashed: $L/v_E$). (c)~Triangular $n_{g,\mathrm{L}}(f)$ vs square ($134.1$); inset: winding $W(\pm B_0)=\pm 1$. (d)~Eq.~(\ref{eq:parity_curve}) at $s\equiv\beta_0/\beta=16$ (dotted: asymptotic floors). (e)~Eq.~(\ref{eq:master}) (filled: $s=16$; open: $s=1$; arrow: T-Mid $s=1$ at $18.0$).}
\label{fig:2}
\end{figure*}

\textit{Coherent slow light and asymptotic delay--radiation floor.}---Figure~\ref{fig:2}(a) maps lossless square $k=0$ modes over $\beta\in[0.965,1.175]\times 10^6~\mathrm{m/s}$ ($k_L R\in[230,280]$) as a periodic anticrossing ladder. Near-pole hybridization lifts $n_g/n_{g,\mathrm{L}}$ to $6$--$10\times$, while mid-gap modes keep a $2.6$--$3.6\times$ baseline down to the hydrodynamic velocity $\beta_F=0.44\times 10^6~\mathrm{m/s}$ in the $4~\mathrm{K}$ degenerate limit ($|k_L|R\approx 615$; Sec.~S5~\cite{SM}). Hard-wall confinement defines positive-definite modal energy $U_{\mathrm{tot}}=U_{\mathrm{air}}+U_{\mathrm{rod}}+U_{\mathrm{kin}}+U_{\mathrm{p}}$ and fluid flux $\mathbf{S}_{\mathrm{fluid}}=\mathrm{Re}(p\mathbf{J}^*)/(2\varepsilon_0\varepsilon_\infty\omega_p^2)$ with pressure $p=(\beta^2/i\omega)\nabla\cdot\mathbf{J}$ (Sec.~S2, Table~S1~\cite{SM}). Since $n_g/n_{g,\mathrm{L}}=(\tilde{U}/\tilde{U}_{\mathrm{L}})(\tilde{P}_{\mathrm{L}}/\tilde{P})$ ($\tilde{U}\equiv U_{\mathrm{tot}}/U_{\mathrm{air}}$, $\tilde{P}\equiv aP_x/U_{\mathrm{air}}$ with axial power flux $P_x$), the near-unit slope in Fig.~\ref{fig:2}(b) shows that internal energy storage accounts for most of the slowdown. For B2, $\tilde{U}/\tilde{U}_{\mathrm{L}}=2.97$ and $\tilde{P}_{\mathrm{L}}/\tilde{P}=1.13$ yield the $3.36\times$ reduction in group velocity, with electron kinetic energy supplying $67\%$ of the added stored energy (Table~S1~\cite{SM}); across an $8$-cell waveguide ($L=8a$), the group delay rises from $218$ to $733~\mathrm{ps}$ [inset of Fig.~\ref{fig:2}(b); Sec.~S2~\cite{SM}].

To derive the $O(1)$ asymptotic floor as $k_L R\to\infty$, we expand Eq.~(\ref{eq:Ym}) for $h_\beta\equiv\beta/c\ll 1$ at fixed $\Omega\equiv\omega/\omega_p>\Omega_{\mathrm{UH}}$ with $k_p\equiv\omega_p/c$ and $k_0\equiv\omega/c$ (Sec.~S1~\cite{SM}). Setting $L\equiv\sqrt{\Omega^2-1-\tilde{\omega}_c^2}$ and $\chi_L\equiv -(\varepsilon_\infty\tilde{\omega}_c)^{-1}$, the lossless inward closure gives $j_{L,m}\simeq\Omega\varepsilon_\infty\chi_L L/h_\beta\sim O(1/h_\beta)$ and leading dissipative admittance perturbation $\delta Y_m^{\mathrm{inw}}=h_\beta\,dY_m$. In the lossless local ($\beta=0$) limit, $Y_m^{\mathrm{loc}}-i\frac{m}{k_p R}\chi_L=\chi_L L^2 j_{T,m}$ with purely imaginary $j_{T,m}$; Eq.~(\ref{eq:dY}) thus reduces to a manifestly nonpositive form:
\begin{equation}
dY_m = \frac{j_{T,m}\bigl(Y_m^{\mathrm{loc}} - i\frac{m}{k_p R}\chi_L\bigr)}{\Omega\varepsilon_\infty\chi_L L}
= -\frac{L}{\Omega\varepsilon_\infty}\,|j_{T,m}|^2 \le 0. \label{eq:dY}
\end{equation}
First-order perturbation of the condensed ribbon operator $\mathcal{M}(q)w=0$ ($q\equiv ka$) using only the local eigenmode $w$ (boundary weights $c_{mj}$, forward flux $F_q=\langle w|\partial_q \mathcal{M}|w\rangle>0$) gives a parameter-free inward-radiation attenuation $\mathrm{Im}(ka)_{\mathrm{rad}}=C=\sum_m C_m$ with every channel $C_m\ge 0$ guaranteed by Eq.~(\ref{eq:dY}):
\begin{equation}
C_m = -\frac{\beta}{c}\frac{k_0 a\,\sum_j |c_{mj}|^2\,\mathrm{Re}(dY_m)}{F_q} \propto \frac{\beta}{c}. \label{eq:Cm}
\end{equation}
Grouping $C=C_{\mathrm{even}}+C_{\mathrm{odd}}$ by azimuthal parity defines the equivalent no-echo radiation rate $\gamma_{\mathrm{rad}}\equiv 2v_{g,\mathrm{L}}\mathrm{Im}(k)_{\mathrm{rad}}=(2c/a n_{g,\mathrm{L}})C$.

For a lossless solid cylinder ($\xi=0$), regularity at the axis selects $J_{|m|}$; under $|m|_{\mathrm{dom}}^2\ll k_L R$, $\Lambda_{L,m}^{\mathrm{inw}}=-i$ is replaced by $\Lambda_{L,m}^{\mathrm{reg}}\simeq -\tan(k_L R-|m|\pi/2-\pi/4)$. This gives $\delta Y_m^{\mathrm{reg}}\simeq ih_\beta\,dY_m\cot(k_L R-|m|\pi/2-\pi/4)$ and a real wavenumber shift $\delta q_{\mathrm{coh}}\simeq -C_{\mathrm{even}}\cot\theta+C_{\mathrm{odd}}\tan\theta$ ($\theta\equiv k_L R-\pi/4$). Away from the poles, we differentiate with respect to $\omega$ at fixed $\beta$ and geometry. Since $d\theta/d\omega=R/v_{g,\mathrm{long}}(\omega)\propto 1/\beta$ and $C_m\propto\beta$, the leading excess group index is
\begin{equation}
\Delta n_{g,\mathrm{coh}}(\theta) \simeq
\left[\frac{C_{\mathrm{even}}}{\sin^2\theta}+\frac{C_{\mathrm{odd}}}{\cos^2\theta}\right]
\frac{R}{a}\frac{c}{v_{g,\mathrm{long}}(\omega)}. \label{eq:parity_curve}
\end{equation}
Because $C_m\ge 0$ and $\csc^2\theta,\sec^2\theta\ge 1$, even a single parity keeps $\Delta n_{g,\mathrm{coh}}>0$, while $\pi/2$-offset even and odd standing waves prevent simultaneous antiresonance. Bounding Eq.~(\ref{eq:parity_curve}) over one radial period via Cauchy--Schwarz yields $(\sqrt{C_{\mathrm{even}}}+\sqrt{C_{\mathrm{odd}}})^2\equiv\eta_p C$ ($\eta_p\in[1,2]$). Using $\gamma_{\mathrm{rad}}$ and round-trip time $\tau_{\mathrm{rt}}\equiv 2R/v_{g,\mathrm{long}}(\omega)$, the asymptotic slow-light floor obeys
\begin{equation}
\frac{\Delta n_{g,\min}}{n_{g,\mathrm{L}}} = \frac{\eta_p}{4}\,(\gamma_{\mathrm{rad}}\tau_{\mathrm{rt}}). \label{eq:master}
\end{equation}
Equation~(\ref{eq:master}) gives the lossless asymptotic minimum of the normalized excess group index over one radial phase period as $\beta\to 0$; at finite $\beta$, mode deformation and bulk-band hybridization can shift this minimum in either direction. Taking $\beta\to 0$ at fixed $\gamma>0$ ($D_{\mathrm{e}}=0$) instead drives $\xi\to\infty$ and suppresses returning echoes.

\begin{figure*}[t]
\centering
\includegraphics[width=0.98\textwidth]{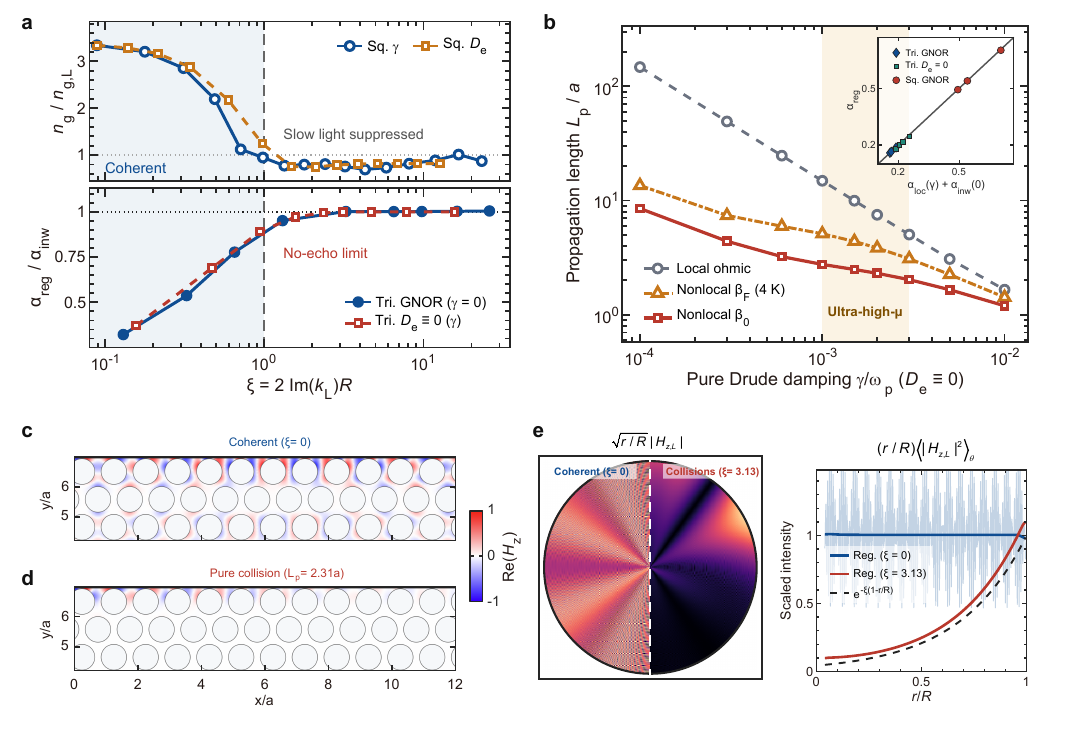}
\caption{Echo-suppressed regime ($\xi\gtrsim 1$). (a)~Shared-$\xi$ crossover: square slow-light suppression (top) and T-Mid approach to $H_m^{(2)}$ for GNOR and $D_{\mathrm{e}}\equiv 0$ (bottom). (b)~Pure-collision $L_p/a$ vs $\gamma/\omega_p$ at T-Mid ($\beta_0$, $\beta_F$); inset: Eq.~(\ref{eq:additive}). (c),(d)~Triangular $\mathrm{Re}(H_z)$: coherent slow light vs pure-collision decay ($\gamma/\omega_p=2\times 10^{-3}, D_{\mathrm{e}}=0, \beta_0$). (e)~Top-rod longitudinal field $\sqrt{r/R}|H_{z,L}|$ (left) and smoothed, rim-normalized $(r/R)\langle|H_{z,L}|^2\rangle_\theta$ (right) for the regular rod ($\xi=0,3.13$) vs inward envelope $e^{-\xi(1-r/R)}$ (dashed).}
\label{fig:3}
\end{figure*}

To test Eq.~(\ref{eq:master}) in a wide-gap geometry, we examine a triangular-lattice Chern PhC ($a=116~\mu\mathrm{m}$, $R=0.40a$, $k_L R\approx 383$--$402$) with a complete local gap of $3.006$--$3.088~\mathrm{THz}$ ($2.69\%$, $7\times$ wider than the square lattice) and reflection winding $W=C_{\mathrm{gap}}=\pm 1$ for $\pm B_0$ [Fig.~\ref{fig:2}(c)]. Its chiral edge branch spans $n_{g,\mathrm{L}}=9.17$ at T-Fast ($3.036~\mathrm{THz}$), $11.36$ at T-Mid ($3.047~\mathrm{THz}$), and $46.25$ at T-Slow ($3.068~\mathrm{THz}$), all with near-balanced parity $\eta_p=1.95$--$2.00$ (Sec.~S3, Fig.~S4, Table~S2~\cite{SM}).

Figure~\ref{fig:2}(d) compares Eq.~(\ref{eq:parity_curve}) with full-wave Bloch calculations across one free spectral range (FSR) at $s=16$ ($k_L R\approx 4050$--$6430$); all four minima closely match Eq.~(\ref{eq:master}) [Figs.~\ref{fig:2}(d),\ref{fig:2}(e); Table~S2~\cite{SM}]. Figure~\ref{fig:2}(e) contrasts $s=16$ with nominal $\beta_0$ ($s=1$), where finite-$\beta$ deviations arise from two mechanisms. In Sq-Ref and T-Slow, $O(1)$ coupling ($C\approx 0.47$--$0.52$) produces nonperturbative momentum shifts $|\delta q|\gtrsim 0.5~\mathrm{rad}$ that \textcolor{black}{lower the minima to $1.38$ and $3.99$, below the asymptotic values $1.83$ and $5.12$}. In T-Mid, inter-rod coupling broadens rod resonances into collective bulk longitudinal-plasmon bands that narrow as $s$ increases; at $s=1$ they overlap both valleys and hybridize with the edge mode, so the minimum rises to $18.0$ before relaxing to $8.58$ ($s=4$) and $6.67$ ($s=16$) (Fig.~S5~\cite{SM}). From Sq-Ref to T-Fast, the predicted attenuation per period $C$ falls $3.3\times$, yet $\Delta n_{g,\min}/n_{g,\mathrm{L}}$ rises from $1.83$ to $7.62$ ($\gamma_{\mathrm{rad}}\tau_{\mathrm{rt}}:3.67\to 15.27$).

\textit{Echo suppression and internal radiation damping.}---In the weak-collision coherent regime ($\xi\ll 1$), first-order perturbation yields $\Gamma_{\mathrm{eff}}=\gamma U_{\mathrm{kin}}/U_{\mathrm{tot}}$ (Sec.~S5~\cite{SM}); the delay--loss product stays nearly unchanged while damping smears high-$|m|$ minigaps. Figure~\ref{fig:3}(a) traces the $\xi\sim 1$ crossover: square-lattice slow light vanishes while the triangular T-Mid attenuation per period $\alpha\equiv\mathrm{Im}(ka)$ approaches $\alpha_{\mathrm{reg}}/\alpha_{\mathrm{inw}}\to 1$ for both GNOR ($\gamma=0$) and pure collisions ($D_{\mathrm{e}}\equiv 0$). Figures~\ref{fig:3}(c)--\ref{fig:3}(e) compare regular-rod fields at T-Mid ($\beta_0$): the lossless mode sits near a strong slow-light resonance ($n_g/n_{g,\mathrm{L}}=23.5$) with nearly flat scaled radial intensity, whereas pure collisions ($\gamma/\omega_p=2\times 10^{-3}, D_{\mathrm{e}}=0, \xi=3.13$) drive decay toward the rod axis with weak return near $r\to 0$ and shorten $L_p\equiv a/(2\alpha)$ to $2.31a$.

\begin{figure*}[t]
\centering
\includegraphics[width=0.98\textwidth]{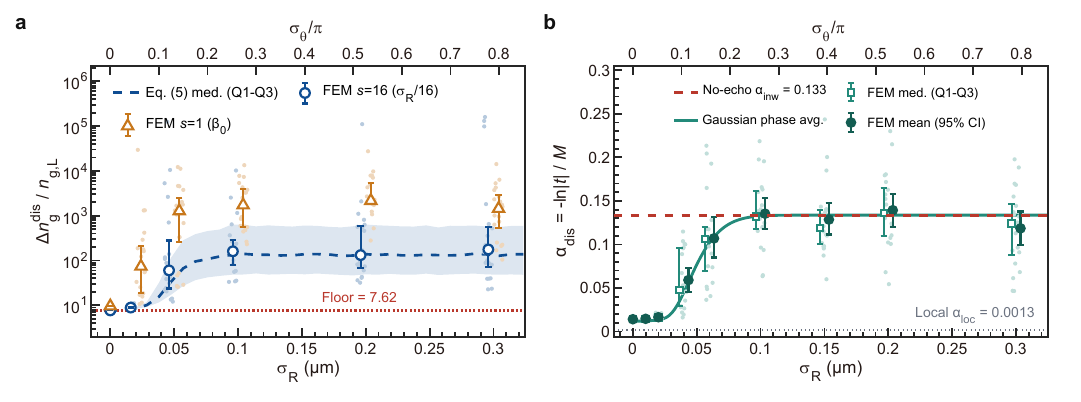}
\caption{Rod-radius disorder in T-Fast slabs ($M=12$ columns $\times 8$ rows, $20$ realizations per $\sigma_R$). (a)~Lossless ($\gamma=0$) excess delay vs $\sigma_R$ ($s=1$, triangles) and $\sigma_R/16$ ($s=16$, circles) at matched phase scatter $\sigma_\theta/\pi$ (top axis); all realizations stay above Eq.~(\ref{eq:master}) ($7.62$, dotted), with $s=16$ tracking Eq.~(\ref{eq:parity_curve}) (dashed, interquartile band). (b)~Weakly damped ($\gamma/\omega_p=5\times 10^{-5}$, $\xi=0.0794$) attenuation approaching $\alpha_{\mathrm{inw}}=0.133$ (dashed) along the Gaussian phase average (solid).}
\label{fig:4}
\end{figure*}

Pure Drude collisions ($D_{\mathrm{e}}=0$) already push the triangular crystal into $\xi\gtrsim 1$, where excess loss depends on mobility $\mu=e/(m^*\gamma)\approx 9.9\times 10^3(\omega_p/\gamma)~\mathrm{cm^2/(V\cdot s)}$ and $\beta$ [Fig.~\ref{fig:3}(b), Table~S3~\cite{SM}]. At $f_p=2.0~\mathrm{THz}$ ($n\approx 1.1\times 10^{16}~\mathrm{cm^{-3}}$), ionized-impurity scattering limits cryogenic bulk $n$-InSb mobility~\cite{Rode1971,Chochol2016}, whereas modulation-doped or multi-quantum-well (MQW) structures access lower damping. For $\gamma/\omega_p=10^{-2}$ ($\mu\approx 10^6~\mathrm{cm^2/(V\cdot s)}$), internal radiation increases attenuation by $1.38\times$ at $\beta_0$ and $1.17\times$ at $\beta_F$; as $\gamma/\omega_p$ drops from $3\times 10^{-3}$ to $10^{-3}$, this enhancement reaches $2.5$--$5.4\times$ at $\beta_0$ and $1.6$--$2.9\times$ at $\beta_F$ (Table~S3~\cite{SM}). For $\xi\gtrsim 1$, total attenuation follows [inset of Fig.~\ref{fig:3}(b)]
\begin{equation}
\alpha_{\mathrm{reg}}(\gamma) \simeq \alpha_{\mathrm{loc}}(\gamma) + \alpha_{\mathrm{inw}}(0), \label{eq:additive}
\end{equation}
where $\alpha_{\mathrm{inw}}(0)$ is the lossless no-echo attenuation [given at first order by $C$ in Eq.~(\ref{eq:Cm})]. Equation~(\ref{eq:additive}) reproduces the full-wave attenuation across both GNOR and pure-collision regimes [inset of Fig.~\ref{fig:3}(b); Sec.~S4, Table~S3, Fig.~S6~\cite{SM}].

\textit{Rod-radius disorder and echo collapse.}---Because a radius change of $\Delta R_{\mathrm{FSR}}\approx 0.35$--$0.38~\mu\mathrm{m}$ shifts $\theta=k_L R-\pi/4$ by $\pi$, realistic fabrication scatter ($\sigma_R\sim 0.1$--$0.3~\mu\mathrm{m}$) randomizes $\theta$ from rod to rod. To test both regimes under disorder, we simulate $12\times 8$ T-Fast slabs with Gaussian radius perturbations around the ordered antiresonance valley [Fig.~\ref{fig:4}; Sec.~S5~\cite{SM}]. In the lossless limit, every realization \textcolor{black}{in T-Fast} at $s=1$ and $16$ (with scatter scaled as $1/s$) stays above the Eq.~(\ref{eq:master}) floor of $7.62$ [Fig.~\ref{fig:4}(a)]. Under weak damping ($\gamma/\omega_p=5\times 10^{-5}$, $\xi\approx 0.08$), a longitudinal wave retains $92\%$ of its amplitude over one round trip; yet for $\sigma_R=0.10$--$0.30~\mu\mathrm{m}$, we find that phase randomization cancels coherent echoes and drives the mean attenuation ($0.118$--$0.139$) directly to the no-echo value $\alpha_{\mathrm{inw}}=0.133$, with negligible backreflection [Fig.~\ref{fig:4}(b)].

\textit{Discussion and conclusion.}---Both lattices operate below the second cyclotron harmonic ($2f_c=3.6~\mathrm{THz}$, $f_c=|\omega_c|/2\pi$) and outside degenerate Landau damping ($k_L v_F/\omega\le 0.64$, $v_F\approx 5.6\times 10^5~\mathrm{m/s}$). Because the longitudinal cyclotron parameter reaches $k_L R_c\approx 1.0$--$1.1$ at $4~\mathrm{K}$ ($R_c=v_F/|\omega_c|$) and $k_L v_{\mathrm{th}}/|\omega_c|\approx 0.5$--$0.8$ at $300~\mathrm{K}$ ($v_{\mathrm{th}}\sim\sqrt{2k_B T/m^*}$), short-wavelength Bernstein-mode corrections require a kinetic Vlasov--Maxwell description; our $n$-InSb calculations thus provide a hydrodynamic benchmark, while Eqs.~(\ref{eq:Cm})--(\ref{eq:additive}) depend only on the radial dispersion. Experimentally, the radiation sink is accessible in cryogenic modulation-doped and MQW lattices, as well as in disordered arrays even for $\xi\ll 1$, whereas the coherent regime favors smaller rods at lower frequencies or 2D-plasmonic GaAs/AlGaAs analogs ($\gamma/\omega_p\sim 10^{-4}$~\cite{Jin2016,Zhang2016}).

In conclusion, we have shown across square and triangular Chern PhCs that radial echoes of rod-confined longitudinal plasmons tie two opposite nonlocal regimes to one local surface coupling $C$: an asymptotically $\beta$-independent slow-light floor in lossless periodic rods, and internal radiation damping once collisions or radius disorder suppress coherent return. Our results extend to other nonlocal plasmonic and polaritonic topological waveguides, where echo control may enable compact THz slow-light buffers, enhanced light--matter interaction, and backscattering-free chiral absorbers.

\begin{acknowledgments}
This work was supported by the National Natural Science Foundation of China (Grant No.~12404143), the Program of Luzhou Science and Technology Bureau (Grants No.~2023JYJ046 and No.~2023JYJ032), and the General Secretariat for Research and Technology (GSRT) and the Hellenic Foundation for Research and Innovation (HFRI) (Grant No.~4509).
\end{acknowledgments}

\textit{Data availability.}---The data and scripts supporting the findings of this Letter are available from the corresponding authors upon reasonable request.

\end{document}